\documentclass[a4paper,11pt]{article}
\usepackage{jheppub}
\hypersetup{hidelinks,pdftitle={A matrix potential from coherent qubit transport},
  pdfauthor={Alisson Matheus Silva}}
\newcommand{\Tr}{\operatorname{Tr}}
\newcommand{\F}[1]{\lVert #1\rVert_{\mathrm F}^{2}}
\newcommand{\V}{\mathcal V}
\newcommand{\D}{\mathcal D}
\newcommand{\pface}{\mathcal P_3}
\newcommand{\pfour}{\mathcal P_4}
\newcommand{\su}{\mathrm{SU}}
\newcommand{\id}{\mathbb I}
\newcommand{\arx}[1]{\href{https://arxiv.org/abs/#1}{\texttt{arXiv:#1}}}

\title{A matrix potential from coherent qubit transport}
\author{Alisson Matheus Silva}
\affiliation{Instituto de F\'isica, Universidade de S\~ao Paulo,\\
Rua do Mat\~ao, 1371, Cidade Universit\'aria, 05508-090, S\~ao Paulo, SP, Brazil}
\emailAdd{alisson.matheus.silva@usp.br}

\abstract{Two channels can transmit a qubit with the same probability
and allow perfect recovery on success, yet disagree when the two
routes are compared coherently. We model each transfer as a two-step
process in which the receiver accepts the carrier before the sender
releases it. A relay then reverses the order of two unitary
operations on the transmitted qubit, allowing their commutator to be
measured through interference. For three laboratories, the
probability measured in such an experiment determines the exact
ground energy of a freely hopping carrier. On a complete network
with uniform hopping and a common energy for the intermediate states,
the sum of these probabilities over triangles determines the leading
shift in the energy of a filled band at weak rotation. Expressed in
terms of the generators of the relative rotations, this shift takes
the form of the quartic commutator potential of bosonic matrix
quantum mechanics. Its coefficient is fixed by the hopping strength
and the energy of the intermediate states. When the generators are
allowed to vary independently with a prescribed kinetic energy, the
low eigenvalues on a bounded domain converge to those of the
corresponding ungauged matrix Hamiltonian. For a qubit,
the triangle sum and a second sum over cycles of length four
determine the entire one-particle spectrum at arbitrary rotation
strength. Reversing the
order of acceptance and release preserves the linear response of each
link while eliminating the induced interaction altogether.}


\begin{document}
\maketitle
\flushbottom

\section{Introduction}
\label{sec:intro}

Suppose that laboratory $A$ sends one half of a Bell pair to
laboratory $C$. If each attempt succeeds independently with
probability $p$ and a fresh pair is prepared after each failure,
the two laboratories need $1/p$ attempts on average to establish
a Bell pair. This statement still holds if the channel applies a
known unitary operation to the transmitted qubit, since the receiver
can undo the operation on that half of the pair alone. A measurement
of the transmission cost therefore leaves undetermined how the
information changes on its way from $A$ to $C$.

The freedom to make this change becomes relevant when there is a
second route through a laboratory $B$. The receiver can still
recover the Bell pair in either case, although the correction
required at $C$ may depend on the route. In the transfer
model considered here, a relay at $B$ reverses the order of two
rotations $P$ and $Q$ of the qubit. If the two paths are recombined
coherently at $C$ before any correction is applied, the amplitude
at the difference output for an input $|\psi\rangle$ is proportional
to $(PQ-QP)|\psi\rangle=[P,Q]|\psi\rangle$.

For the ground energy to remain unchanged when the rotations are
introduced, the two routes must carry the amplitude at $A$ into
the same amplitude at $C$. Two distinct $\su(2)$ matrices $PQ$
and $QP$ cannot agree on a nonzero vector. For weak rotations
on a complete network, we show that the leading shift in the energy of a
filled band takes the form
\begin{equation}
 V(X)=g\sum_{a<b}\Tr\bigl([X^a,X^b]^\dagger[X^a,X^b]\bigr),
 \qquad g>0 ,
 \label{eq:target}
\end{equation}
where the Hermitian matrices $X^a$ generate the relative rotations
of the qubit. The same interaction occurs in the dimensional
reduction of Yang\textendash Mills theory to quantum mechanics
\cite{Taylor}. In that reduction the spatial derivatives drop out
of the field strength and its spatial components are proportional
to $i[X^a,X^b]$. The magnetic energy then has the form
\eqref{eq:target}. Here the laboratories have no prescribed
positions and the interaction arises from the motion of the carrier.

The order of the rotations follows from the way the carrier is
transferred. In a direct transfer $C$ accepts the carrier before
$A$ releases it. With $B$ acting as a relay, $A$ can release it
before $C$ accepts it. Interference between the two orders of a
pair of gates can be measured experimentally \cite{Procopio}.
The comparison requires a coherent implementation, since the
reduced channels do not specify their relative phase \cite{Abbott}.

The hopping Hamiltonian retains the intermediate states in which
two laboratories share a single carrier. At zero rotation,
spectroscopy fixes the hopping magnitude $t$ and the energy
$\delta$ of these states relative to a single active site.
For three laboratories the probability at the difference output
then determines the ground energy exactly.

A fourth laboratory introduces cycles that visit all four sites.
The two families of networks in section~\ref{sec:sharp} have the
same interference probabilities on every triangle and different
ground energies. On a complete network with uniform hopping and a
common intermediate energy, a single additional sum over cycles
of length four suffices to reconstruct the entire one-particle
spectrum.

For $n\geq4$ laboratories with $\su(2)$ contacts, let $\pface$ and
$\pfour$ denote the sums of the difference probabilities over
triangles and simple cycles of length four, respectively, counting
each cycle once. With the single-site energy set to zero, the
lowest one-particle energy is
\begin{equation}
 \varepsilon_{\min}=
 \frac{\delta-\sqrt{\delta^2+4t^2(n-2+z_*)}}{2},
 \label{eq:firstenergy}
\end{equation}
where $z_*$ is the largest root of
\begin{equation}
 z^4-nz^3+4\pface z-4\bigl[(n-3)\pface-\pfour\bigr]=0 .
 \label{eq:firstpoly}
\end{equation}
Together with the levels fixed by $n,t,\delta$, the four roots
determine the full spectrum. The degree is independent of $n$
because each laboratory uses the same unitary at every activation.

A more general estimate applies to reciprocal link unitaries
acting on $k$ internal states. Near path independence, the triangle
sum predicts the shift in the sum of the lowest $k$ one-particle
energies with an error of order $\pface^{3/2}$. The two families
of qubit contacts attain this order. The estimate relates a
moment of the full spectrum of the connection matrix to the
energy of an occupied band. The first two moments constrain
the accuracy with which the third moment determines this energy.

The quartic dependence in \eqref{eq:target} follows from the
order at which the two route amplitudes first differ. The terms
linear in the rotation strength are the same in $PQ$ and $QP$,
so the commutator is of second order and its squared norm is of
fourth order. The spectral estimate fixes the coefficient $g$
in terms of the hopping Hamiltonian. For a qubit, the exact solution also identifies the
part of the sixth-order energy shift that the triangle sum misses.

\subsection{Relation to previous work}

Inequivalent products of unitaries along two paths also occur
in the propagation Hamiltonians studied by Bausch and Crosson \cite{Bausch}. The six-state ring in
section~\ref{sec:triangle} is a special case of the cyclic spectrum
in ref.~\cite{Churilov} and fixes the relation between the detector
probability and the ground energy for a single triangle.

The difference probability on a triangle is proportional to the
Wilson action on that face \cite{Jiang}. Connection Laplacians
relate consistency of transport to eigenvalues \cite{Bandeira},
and spectra of $\su(2)$ hopping have been calculated on polyhedral
graphs \cite{Avishai}. More generally, cycle expansions of
determinants for vector bundles and unit quaternion gains relate
spectra to loop traces \cite{Kenyon,Belardo,Cui}. Cheng
\cite{Cheng} establishes the equivalence between the full family
of spectra obtained by varying the edge weights independently
and the traces on all simple cycles. In the present model the
weights are fixed and a single contact at each laboratory
constrains the link unitaries. Under these assumptions the
spectrum and the pair of sums $(\pface,\pfour)$ determine each
other. Section~\ref{sec:exact} derives the quartic polynomial and
its relation to Seidel matrices.

The group commutator occurs in the reduced plaquette of Eguchi
and Kawai \cite{Eguchi}. A quartic without a quadratic term
also follows from plaquette interactions in the construction of
Arkani-Hamed et al.\ \cite{Moose}. Loop terms can arise from
virtual transitions of auxiliary particles \cite{Zohar}, a
lattice spectral action \cite{Marcolli} or integration over
matrix fields on a graph \cite{Matsuura}. Buckley-Bonanno,
Eckstein and Yelin \cite{Buckley} extract a Euclidean matrix
weight from a driven fidelity measurement. The quantity derived
below is the change in the ground energy of a static Hamiltonian
containing only transitions between adjacent configurations.
The filling and the intermediate energies enter its coefficient.

Throughout, $\hbar=1$, traces are unnormalised and
$\F{M}=\Tr(M^\dagger M)$. Sections~\ref{sec:band}
and~\ref{sec:exact} establish the spectral estimate and the
exact qubit solution. Section~\ref{sec:potential} derives the
potential for fixed controls, and section~\ref{sec:slow} examines
the low energy limit when the controls become dynamical.

\section{From successful transmission to coherent transport}
\label{sec:triangle}

\subsection{Reversibility of a successful transfer}

In the original model six laboratories occupy the vertices of an
octahedron. Two qubits on each edge exchange excitations with
a flag on the carrier, leaving the message qubit unchanged.
For the preparation in appendix~\ref{app:contact} the flag
indicates success with probability $p_e=2/3$, so sharing a Bell
pair costs $3/2$ attempts on average with fresh links. A successful
transfer from $i$ to $j$ may also rotate the message according to
\begin{equation}
 \mathcal M_{ji}(\rho)=p_e U_{ji}\rho U_{ji}^\dagger,\qquad
 e=\{i,j\},\qquad U_{ji}\in\su(2).
 \label{eq:message}
\end{equation}
Applying $U_{ji}^\dagger$ restores the input and its correlations
with any reference, leaving the transmission cost and
\eqref{eq:area} unchanged. A \emph{spin rotation} acts on the
Bloch vector of the logical qubit, whose physical encoding need
carry no angular momentum.

Even when the messages agree, the links and flags can retain a
record of the route. Let the direct and relayed implementations
have success probabilities $w_{\rm d},w_{\rm r}$, unitaries
$U_{\rm d},U_{\rm r}$ and normalised records $|d\rangle,|r\rangle$
independent of the input. With an equal initial split and a
balanced final splitter, the difference probability conditional
on success is
\begin{equation}
 p_-=\frac12-
 \frac{\sqrt{w_{\rm d}w_{\rm r}}}{w_{\rm d}+w_{\rm r}}
 \operatorname{Re}\bigl(\langle d|r\rangle
 \langle\psi|U_{\rm d}^\dagger U_{\rm r}|\psi\rangle\bigr).
 \label{eq:records}
\end{equation}
Orthogonal records eliminate the interference term. Unequal
weights can give $p_->0$ even for identical operations and
records. The following comparisons assume lossless paths,
identical records, matched arrival times and calibrated scalar
phases. Equilibration of the flag alone does not ensure coherence.

\subsection{The intermediate state of a transfer}

One or two laboratories are active at a time. The intermediate
configuration $AC$ carries a single logical qubit. Activating
$i$ applies $S_i\in\su(2)$ independently of the other label,
and deactivating it applies $S_i^\dagger$. Since a step changes
one label and at least one must remain active, a transfer from
$i$ to $j$ activates $j$ first,
\begin{equation}
 i\xrightarrow{S_j}ij\xrightarrow{S_i^\dagger}j,\qquad
 U_{ji}=S_i^\dagger S_j,\qquad U_{ij}=U_{ji}^\dagger .
 \label{eq:pair}
\end{equation}
A common change of basis on the pair configurations sets
$S_B=\id$. With $P=S_A^\dagger$ and $Q=S_C$ the two routes are
\begin{equation}
 \begin{aligned}
 A&\xrightarrow{Q}AC\xrightarrow{P}C
 &&\qquad U_{\rm d}=PQ,\\
 A&\xrightarrow{\id}AB\xrightarrow{P}B
   \xrightarrow{Q}BC\xrightarrow{\id}C
 &&\qquad U_{\rm r}=QP .
 \end{aligned}
 \label{eq:routes}
\end{equation}
The relay lets $A$ release the carrier before $C$ accepts it.
If a common empty configuration replaces the pair states, release
comes first on every link. Then $\widetilde U_{ji}=S_j S_i^\dagger$
and $\widetilde U_{jr}\widetilde U_{ri}=\widetilde U_{ji}$ for
every relay $r$, even for noncommuting contacts. Both rules have
the same linear response $i(H_j-H_i)$ for
$S_i=\id+isH_i+O(s^2)$.

\subsection{The interference probability}

The difference amplitude in \eqref{eq:routes} is
$[P,Q]|\psi\rangle/2$. Averaging over an orthonormal basis gives
\begin{equation}
 p_-=\frac18\F{[P,Q]}
     =\frac12\left(1-\frac12\operatorname{Re}\Tr W\right),
 \qquad W=(QP)^\dagger PQ .
 \label{eq:click}
\end{equation}
The closed product $W$ has eigenvalues $e^{\pm i\phi}$,
$0\leq\phi\leq\pi$. Since $W+W^\dagger=2\cos\phi\,\id$, every
normalised input gives $p_-=\sin^2(\phi/2)$. For example, take
\begin{equation}
 P=e^{-iX},\qquad Q=e^{-iY},\qquad X=x\sigma_z,\qquad Y=y\sigma_x .
 \label{eq:pauli}
\end{equation}
Multiplying the Pauli rotations gives
\begin{equation}
 [P,Q]=-2i\sin x\sin y\,\sigma_y,\qquad
 p_-=\sin^2 x\sin^2 y .
 \label{eq:sines}
\end{equation}
At $x=y=\pi/2$ the products differ by a sign. Each route gives
the same output density matrix, yet $p_-=1$. For small rotations
the first difference comes from the terms $-XY$ and $-YX$.
With $\rho^2=x^2+y^2$ this gives
\begin{equation}
 p_-=x^2y^2+O(\rho^6)=\frac18\F{[X,Y]}+O(\rho^6).
 \label{eq:smallp}
\end{equation}
The trace comes from the input ensemble and the square from
the Born rule. An energy scale enters through the hopping dynamics.

\subsection{The ground energy of a carrier on a triangle}

Let the carrier hop around the ring $A,AC,C,BC,B,AB$ with
zero on-site energies. A forward step has amplitude $-tV_j$,
where $t>0$ and $V_j$ is the rotation in \eqref{eq:routes}.
The reverse amplitude is $-tV_j^\dagger$. For normalised
two-component amplitudes $f_j$ with $f_7=f_1$,
\begin{equation}
 \boxed{\displaystyle
 \langle H\rangle+2t=t\sum_{j=1}^6
 \|f_{j+1}-V_j f_j\|^2 .}
 \label{eq:ringform}
\end{equation}
At zero rotation a constant state attains $-2t$. To retain this
energy every square must vanish, so $PQf_A=QPf_A$ or $Wf_A=f_A$.
A nonidentity $\su(2)$ matrix fixes no nonzero qubit vector.
The ground energy therefore rises whenever $p_->0$.

Transporting the basis along five steps leaves $W$ on the last.
In its two eigenspaces the allowed phase increments are
$(2\pi m\pm\phi)/6$, $m=0,\ldots,5$. The lowest energy is
$-2t\cos(\phi/6)$, giving the exact shift per carrier
\begin{equation}
 \Delta\varepsilon
 =2t\left[1-\cos\left(\frac{\arcsin\sqrt{p_-}}{3}\right)\right]
 =\frac{t}{9}p_-+O(t p_-^2).
 \label{eq:ring}
\end{equation}
This is the six-step case of ref.~\cite{Churilov}, theorem III.2
and corollary III.4, with $H+2t\id=2t H_{\rm hist}$.
Substitution of \eqref{eq:smallp} gives
\begin{equation}
 \Delta\varepsilon=\frac{t}{72}\F{[X,Y]}+O(t\rho^6)
                  =\frac{t}{9}x^2y^2+O(t\rho^6).
 \label{eq:restricted}
\end{equation}
At $x=0$ the curvature in $x$ is $2t\sin^2 y/9$ for any $y$ by
\eqref{eq:ring}, so varying one setting probes its interaction
with the other.

\section{From triangle probabilities to the energy of a filled band}
\label{sec:band}

Each triangle of a larger network admits the comparison in
section~\ref{sec:triangle}. Two triangles sharing a link also
share the amplitudes at its ends, so minimising the energy on
each ring separately need not give a state of the network.
The relation between the measured probabilities and the energy
must therefore be derived for the full hopping Hamiltonian.

\subsection{Eliminating the pair amplitudes}

Consider $n\geq3$ laboratories with a direct transfer between
every pair and one intermediate configuration on each edge.
The carrier has $k$ internal states, with $k=2$ for a qubit.

Let $f_i\in\mathbb C^k$ be the amplitudes on the single labels and
assign the pair configurations a common energy $\delta$ relative
to the singles. In the two sectors the one-particle Hamiltonian is
\begin{equation}
 H=\begin{pmatrix}0&-R^\dagger\\-R&\delta\id\end{pmatrix},
 \qquad (Rf)_{ij}=t(S_j f_i+S_i f_j),\quad i<j .
 \label{eq:fullH}
\end{equation}
The hopping magnitude $t>0$ is independent of the settings, and
the detuning $\delta$ can have either sign. Both parameters are
independent of the success rates in appendix~\ref{app:contact}.
For a transfer from $i$ to $j$, both terms in $(Rf)_{ij}$ belong
to the same intermediate configuration. Their difference has
norm $t\|f_j-U_{ji}f_i\|$. Summing the squared mismatches on
the network defines the connection Laplacian $L$,
\begin{equation}
 \langle f,Lf\rangle=\sum_{i<j}\|f_j-U_{ji}f_i\|^2,\qquad
 U_{ji}=S_i^\dagger S_j .
 \label{eq:L}
\end{equation}
Thus the consistency condition in \eqref{eq:ringform} can be
tested using the amplitudes on the single labels alone.
Adding the squares of the sum and difference of the two terms
in $(Rf)_{ij}$ gives the exact identity
\begin{equation}
 R^\dagger R=t^2\bigl(2(n-1)\id-L\bigr).
 \label{eq:gram}
\end{equation}
This reduction also holds for arbitrary reciprocal unitaries
$U_{ji}=U_{ij}^\dagger$ if the two terms in $(Rf)_{ij}$ are
replaced by $t U_{ji}f_i$ and $t f_j$. It allows the following
spectral estimate to be made independently of the local
factorisation in \eqref{eq:pair}.

Write the eigenvalues of $L$ in increasing order as $\lambda_\alpha$
and set $\D=\sqrt{\delta^2+8(n-1)t^2}$. At zero rotation $L$ has
$k$ constant zero modes and all its other eigenvalues equal $n$.
The lowest $k$ levels of $H$ then have energy
$\varepsilon_0=(\delta-\D)/2$. For general transport the first
$k$ eigenvalues of $L$ are at most $n-1$ by the variational
principle applied to vectors supported at one site. The associated
singular values of $R$ are therefore positive. Diagonalising the
two-dimensional block of $H$ for each such singular value gives
\begin{equation}
 \varepsilon_\alpha=\varepsilon_0+h(\lambda_\alpha),\qquad
 h(\lambda)=\frac{\D-\sqrt{\D^2-4t^2\lambda}}2 ,
 \qquad 1\leq\alpha\leq k.
 \label{eq:h}
\end{equation}
These are the lowest $k$ levels since $h$ is increasing and they
lie strictly below both bare energies. This calculation does not
require a large detuning.

For $k$ identical noninteracting fermions filling this band,
the shift in the ground energy relative to $k\varepsilon_0$ is
$\Delta E_k=\sum_{\alpha=1}^k h(\lambda_\alpha)$. For $k>2$
a single carrier could occupy an invariant direction while the
transport acts nontrivially on its orthogonal complement. Filling
the band includes the energy shifts of all $k$ modes that were
degenerate at zero rotation. For $\su(2)$ links let $\mathcal K$ denote complex conjugation.
The antiunitary $i\sigma_y\mathcal K$ acting at every site commutes
with $L$ and squares to $-\id$.
Thus the two lowest eigenvalues agree and the one-carrier shift
is $\Delta E_2/2$.

\subsection{An estimate from triangular loops}
\label{sec:moments}

For each unordered triangle choose one orientation and define
\begin{equation}
 p_{ij\ell}=\frac{\F{U_{\ell j}U_{ji}-U_{\ell i}}}{4k}
 =\frac12\left(1-\frac1k\operatorname{Re}\Tr
  (U_{i\ell}U_{\ell j}U_{ji})\right),\qquad
 \pface=\sum_{i<j<\ell}p_{ij\ell}.
 \label{eq:faces}
\end{equation}
Each experiment uses the input $\id/k$. Reversing a loop takes its
adjoint and changing the base point conjugates it. Both leave the
probability invariant. The sum $\pface$ refers to separate
experiments and can exceed unity.

Near path independence the measured sum $\pface$ determines the
leading shift in the energy of the occupied band. For fixed
$n,k,t,\delta$ the result is
\begin{equation}
 \boxed{\displaystyle
 \Delta E_k=\frac{4kt^2}{n^2\D}\,\pface+O(\pface^{3/2}) .}
 \label{eq:prediction}
\end{equation}
The probabilities measure the disagreement between the routes.
The factor multiplying their sum converts this disagreement into
an energy and can be determined by spectroscopy at zero rotation.
In particular, changing $\delta$ at fixed link unitaries changes
this factor while leaving every $p_{ij\ell}$ unchanged.

With $d=12k\pface/n^3$, the error satisfies the finite bound
\begin{equation}
 \left|\Delta E_k-\frac{4kt^2}{n^2\D}\,\pface\right|
 \leq\frac{nt^2}{3\D}\bigl(3d^2+(2d)^{3/2}\bigr)
      +\frac{4n^2t^4}{\D^3}d^2 .
 \label{eq:bound}
\end{equation}
Only equal hopping magnitudes, common detuning and reciprocal
unitaries are needed here. For $n=3$, $k=2$ and $\delta=0$,
$\D=4t$. Dividing \eqref{eq:prediction} by two recovers the
coefficient $t/9$ in \eqref{eq:ring}.

The proof uses the fact that the first closed walks sensitive to
the link unitaries have length three. Put $B=\id-L/n$. Every block of $nB$ is
unitary, with the identity on the diagonal. The triangle and
Cauchy inequalities on each block row give $\|B\|\leq1$.
Counting walks of length at most three gives
\begin{equation}
 \Tr B=\Tr B^2=k,\qquad k-\Tr B^3=d .
 \label{eq:moments}
\end{equation}
In the cubic trace a walk that repeats a vertex contributes its
value at zero rotation. Each triangle occurs three times in
each orientation, giving a total deficit $12k p_{ij\ell}$ before
division by $n^3$.

Write the largest $k$ eigenvalues of $B$ as $1-a_\alpha$ and
the others as $b_\nu$. Put $\eta=\sum_\alpha a_\alpha
=\sum_{\alpha=1}^k\lambda_\alpha/n$. The sum of the largest $k$
eigenvalues is the maximum of $\Tr(BM)$ over $0\leq M\leq\id$
with $\Tr M=k$. Taking $M=B^2$ gives $k-\eta\geq k-d$. Expanding
the two higher moments now yields
\begin{align}
 \sum_\alpha a_\alpha^2+\sum_\nu b_\nu^2&=2\eta,\nonumber\\
 d-3\eta&=-\sum_\alpha a_\alpha^2(3-a_\alpha)-\sum_\nu b_\nu^3 .
 \label{eq:deficit}
\end{align}
Since $a_\alpha\geq0$, these equations give
$|d-3\eta|\leq 3\eta^2+(2\eta)^{3/2}\leq 3d^2+(2d)^{3/2}$.
Finally, rationalising \eqref{eq:h} gives
\begin{equation}
 0\leq h(\lambda)-\frac{t^2}{\D}\lambda
 =\frac{4t^4\lambda^2}
 {\D\bigl(\D+\sqrt{\D^2-4t^2\lambda}\bigr)^2}
 \leq\frac{4t^4}{\D^3}\lambda^2 .
\end{equation}
Summing and using $\sum_{\alpha=1}^k\lambda_\alpha^2\leq n^2\eta^2$
proves \eqref{eq:bound}. The exponent $3/2$ is attained by the
qubit contacts in section~\ref{sec:sharp}.

For the local transfer rule \eqref{eq:pair}, a rotation of strength
$s$ gives a difference amplitude of order $s^2$ on each triangle.
Consequently $\pface=O(s^4)$ and the error in
\eqref{eq:prediction} is $O(s^6)$. It suffices to calculate the
triangle probabilities to fourth order to obtain the leading
interaction energy.

\section{The matrix potential at fixed laboratory settings}
\label{sec:potential}

\subsection{From relative rotations to the commutator potential}

To allow both the axes and strengths of the rotations in
\eqref{eq:restricted} to vary, take $S_i\in\mathrm{U}(k)$ in
\eqref{eq:pair}. Near a common setting, write
\begin{equation}
 S_i(s)=\id+is H_i+O(s^2),\qquad H_i=H_i^\dagger .
 \label{eq:response}
\end{equation}
Common left multiplication leaves the links unchanged, so the
generators can be centred, $\sum_i H_i=0$. If the columns of
$O$ are an orthonormal basis of the subspace of $\mathbb R^n$
perpendicular to the constant vector, the relative coordinates are
\begin{equation}
 X^a=\sum_i O_{ia}H_i,\qquad H_i=\sum_{a=1}^{n-1} O_{ia}X^a .
 \label{eq:coords}
\end{equation}
Orthogonality on both indices of the commutator gives
\begin{equation}
 \V(X)=\sum_{a<b}\F{[X^a,X^b]}=\sum_{i<j}\F{[H_i,H_j]} .
 \label{eq:V}
\end{equation}
Four laboratories and a qubit thus give three $2\times2$ matrices,
independently of spatial dimension. In the frames
$f_i\mapsto S_i^\dagger f_i$ the link operators become
\begin{equation}
 V_{ji}=S_j^\dagger S_i^\dagger S_j S_i
       =\id+s^2 C_{ji}+O(s^3),\qquad C_{ji}=[H_i,H_j].
 \label{eq:residual}
\end{equation}
The second derivatives cancel between each contact and its
inverse, leaving only the generators at this order. On the
complete graph any antisymmetric array $C_{ji}$ satisfies
\begin{equation}
 \sum_{i<j<\ell}\F{C_{\ell j}+C_{ji}+C_{i\ell}}
 =n\sum_{i<j}\F{C_{ji}}-\sum_j\F{\sum_i C_{ji}} .
 \label{eq:triangleid}
\end{equation}
Each edge occurs in $n-2$ triangles. Edges sharing a vertex
occur together once, with the opposite cross term to that in
the row sum. Here $\sum_i C_{ji}=[\sum_i H_i,H_j]=0$, and
the two routes in \eqref{eq:faces} differ in these frames by
\[
 V_{\ell j}V_{ji}-V_{\ell i}
 =s^2(C_{\ell j}+C_{ji}+C_{i\ell})+O(s^3).
\]
The norm is invariant under the frame change. Summing its
square with weight $1/(4k)$ gives
\begin{equation}
 \pface=\frac{ns^4}{4k}\V(X)+O(|s|^5).
 \label{eq:facequartic}
\end{equation}
Substitution in \eqref{eq:prediction} gives equal weight to
every pair of relative generators,
\begin{equation}
 \boxed{\displaystyle
 \Delta E_k=\frac{t^2s^4}{n\D}
 \sum_{a<b}\Tr\bigl([X^a,X^b]^\dagger[X^a,X^b]\bigr)
 +O(|s|^5) .}
 \label{eq:quartic}
\end{equation}
The couplings in \eqref{eq:fullH} move a carrier between adjacent
configurations. Filling the lowest $k$ levels induces
\eqref{eq:target} with coefficient $t^2/(n\D)$ at order $s^4$.
The measured $\pface$ predicts the energy to within $O(s^6)$,
although expanding $\pface$ itself can introduce a fifth-order
term.

For $x=su$, $y=sv$ in \eqref{eq:pauli}, centring the generators
$u\sigma_z,0,-v\sigma_x$ gives three commutators of squared norm
$8u^2v^2/9$. With $\delta=0$, the leading shift for two carriers
is $2tx^2y^2/9$, twice \eqref{eq:restricted}.

\subsection{Locality and competing quadratic terms}
\label{sec:protection}

If $t$ depends on the controls, the reference energy
$k(\delta-\D)/2$ can acquire a quadratic term. For a qubit
with two angles $a,b$ and activation amplitude $-T(a,b)$,
the singular values stay fixed under the covariance condition
\begin{equation}
 T(a+\alpha,b+\beta)=e^{-i\beta\sigma_z}T(a,b)e^{i\alpha\sigma_z}.
 \label{eq:cov}
\end{equation}
The shifts act by changes of basis in the two sectors.
Imposing also $T(0,0)=\sigma_y T(0,0)^*\sigma_y$, with $*$
denoting entrywise conjugation, gives
$T(0,0)=c\id+i\boldsymbol d\cdot\boldsymbol\sigma$ for real
$c,\boldsymbol d$. The two singular values coincide and every
nonzero contact has the form
\begin{equation}
 T(a,b)=t e^{-ib\sigma_z}G e^{ia\sigma_z},\qquad
 G\in\su(2),\qquad t=\sqrt{c^2+|\boldsymbol d|^2}.
 \label{eq:localT}
\end{equation}
The antiunitary symmetry need not represent physical time
reversal. For $G^\dagger\sigma_zG=\sigma_x$, removing $G$ by a
common pair basis change recovers \eqref{eq:pauli} at
$(x,0),(0,0),(0,y)$. In general the generators lie in the span
of $\sigma_z$ and $G^\dagger\sigma_zG$.

A scalar energy of one setting must be constant under these
shifts, but $\mu[1-\cos(a_i-a_j)]$ respects both and starts at
second order. The model excludes such terms by taking the bare
energies independent of the controls and each coupling local
to the laboratory whose status changes. The symmetry alone
does not ensure radiative stability.

\subsection{Dependence on the graph and the octahedral example}
\label{sec:oct}

On a connected regular graph of degree $d_G$, \eqref{eq:gram}
holds with $d_G$ replacing $n-1$ and $L$ restricted to the
available edges. With $\D_G=\sqrt{\delta^2+8d_Gt^2}$ the
filled-band shift becomes
\begin{equation}
 \Delta E_k=\frac{t^2s^4}{n\D_G}
 \min_{\{D_i\}}\sum_{\{i,j\}\in E(G)}
 \F{C_{ji}-(D_j-D_i)}+O(|s|^5).
 \label{eq:regular}
\end{equation}
The minimum runs over anti-Hermitian $D_i$ with zero sum.
In the frames of \eqref{eq:residual} the perturbation is $O(s^2)$
and the constant modes are isolated by connectedness. Projecting
a constant basis onto the lowest $k$ modes and orthonormalising
gives blocks $(\id+s^2D_i+O(s^3))/\sqrt n$ up to a common basis
choice. In \eqref{eq:L} Hermitian parts of $D_i$ cannot reduce the
sum since $C_{ji}$ is anti-Hermitian. Conversely $e^{s^2D_i}/\sqrt n$
gives trial blocks for every anti-Hermitian choice. Minimising
the trace with $h'(0)=t^2/\D_G$ proves \eqref{eq:regular}.

On the complete graph the row sums vanish and $D_i=0$ is optimal.
On the octahedron choose opposite vertices with $S_1=e^{is\sigma_x}$
and $S_2=e^{is\sigma_z}$ and all other contacts trivial. Since no
edge joins the two nontrivial contacts, every $V_{ji}$ in
\eqref{eq:residual} is the identity. The spectrum is unchanged
for all $s$ despite the noncommuting generators.

\section{From the induced potential to matrix mechanics}
\label{sec:slow}

If the settings $X$ can move, the carrier ground energy
\eqref{eq:quartic} provides a potential for their motion.
The quantum Hamiltonian also requires a kinetic energy for $X$
and control of transitions to excited carrier states.

\subsection{Dynamical controls and their kinetic energy}

To vary all matrix entries independently, extend the two-angle
contact \eqref{eq:localT} to a unitary setting $W_i\in\mathrm U(k)$
mapping the single to the pair space. The local amplitude
$-T(W_i)$ must transform covariantly under common basis changes
in the two sectors,
\begin{equation}
 T(L W R^\dagger)=L T(W)R^\dagger,\qquad L,R\in\mathrm U(k).
 \label{eq:biunitary}
\end{equation}
Taking $L=R$ at $W=\id$ makes $T(\id)$ scalar, hence $T(W)=tW$
after a constant rephasing of the pair sector. This gives
\eqref{eq:fullH} with $S_i=W_i$.

For $W_i=\exp(isH_i)$ with \eqref{eq:coords}, only the relative
coordinates $X^a$ move. Fixing the common coordinate is an
additional dynamical assumption. The product metric induces
\begin{equation}
 \frac{1}{s^2}\sum_i\Tr(dW_i^\dagger dW_i)
 =\sum_i\Tr[(dH_i)^2]+O(s^2)
 =\sum_a\Tr[(dX^a)^2]+O(s^2).
 \label{eq:metric}
\end{equation}
The linear term cancels by cyclicity and the last equality uses
orthonormality in \eqref{eq:coords}. The leading metric is flat,
with inertia still to be specified.

\subsection{Convergence of the low eigenvalues}

Let $X$ range over a bounded smooth domain $\Omega$ with the
flat metric of \eqref{eq:metric} and Dirichlet boundary conditions.
A fixed linear subspace with its induced metric is also allowed.
Write $H^{(k)}(s,X)$ for the sum of $k$ copies of \eqref{eq:fullH}
on the antisymmetric $k$-particle space of the complete network.
Assigning the controls mass $M/s^4$, $M>0$, puts their kinetic
energy at the order of \eqref{eq:quartic}. Subtracting
$k\varepsilon_0$ and dividing by $s^4$ gives
\begin{equation}
 \mathcal H_s=-\frac{\Delta_X}{2M}
 +\frac{H^{(k)}(s,X)-k\varepsilon_0\id}{s^4}.
 \label{eq:fullslow}
\end{equation}
At fixed $t,\delta$ the lowest eigenvalue of the matrix term,
$\Delta E_k/s^4$, tends uniformly on $\overline\Omega$ to
$t^2\V(X)/(n\D)$ by \eqref{eq:quartic}. For each fixed index,
counting multiplicities, the eigenvalues of $\mathcal H_s$
converge as $s\to0$ to those of
\begin{equation}
 \boxed{\displaystyle
 \mathcal H_{\rm eff}=-\frac{\Delta_X}{2M}
 +\frac{t^2}{n\sqrt{\delta^2+8(n-1)t^2}}
 \sum_{a<b}\Tr\bigl([X^a,X^b]^\dagger[X^a,X^b]\bigr) .}
 \label{eq:effective}
\end{equation}
The carrier spectrum fixes the coupling, leaving $M$ independent.
Writing $X^a=\sum_\mu x^a_\mu T_\mu$ in a Hermitian basis with
$\Tr(T_\mu T_\nu)=\delta_{\mu\nu}$ and
$\Pi_a=-i\sum_\mu T_\mu\partial/\partial x^a_\mu$ gives kinetic
energy $\sum_a\Tr(\Pi_a^2)/(2M)$. The potential is independent
of the trace components and equals
$-t^2\sum_{a,b}\Tr([X^a,X^b]^2)/(2n\D)$ in the ordered convention
of matrix mechanics \cite{Taylor}.

At $s=0$ filling the isolated band gives a simple many-body
ground state $v_0$. Compactness of $\overline\Omega$ ensures a
uniform gap for small $s$. The perturbation and its first $X$
derivatives are uniformly $O(s)$, so the resolvent formula for
the spectral projection, applied to $v_0$ and normalised, gives
\begin{equation}
 \|v_s-v_0\|=O(|s|),\qquad \|\nabla_X v_s\|=O(|s|).
 \label{eq:frame}
\end{equation}
These estimates use the original basis. For the variational
upper bound take trial functions $fv_s$ with $f$ in the span
of the first finitely many eigenfunctions of \eqref{eq:effective}.
Terms involving derivatives of $v_s$ vanish in the limit by
\eqref{eq:frame}, and the potential converges uniformly.

Conversely the matrix term in \eqref{eq:fullslow} is nonnegative
by \eqref{eq:h} and its gap is at least $c/s^4$ for some $c>0$.
Normalised states of bounded energy thus have bounded Dirichlet
norm and an $O(s^2)$ component in $L^2$ perpendicular to $v_s$.
Compactness of $H^1_0(\Omega)$ in $L^2(\Omega)$ gives a subsequence
converging to $fv_0$. Weak lower semicontinuity bounds the kinetic
energy from below, and the pointwise lowest eigenvalue gives
the corresponding potential bound. Applying these bounds to the
first finitely many orthonormal eigenstates and their linear
combinations proves the reverse inequality.

The term $|f|^2\|\nabla_Xv_s\|^2/(2M)$ in the kinetic energy
density can be of order $s^2$, the order of a static sixth-order
correction after rescaling. Such a correction alone therefore
cannot determine the next quantum Hamiltonian.

Equation~\eqref{eq:effective} describes ungauged bosonic matrix
mechanics \cite{Maldacena}. Simultaneous conjugation is a global
symmetry for invariant $\Omega$, and no Gauss law selects singlets.
The fermions fill the band without a prescribed supersymmetry.
The spectral limit keeps $n,k,\Omega$ fixed and does not address
real time evolution or the large matrix limit of ref.~\cite{BFSS}.

\subsection{A single qubit with two moving angles}

For a single carrier on the triangle \eqref{eq:pauli} at
$\delta=0$, the ground doublet remains isolated near the origin.
Projecting and orthonormalising its unperturbed basis gives
\eqref{eq:frame} for both vectors. Taking $x=su$, $y=sv$ with
masses $M/s^4$ for $u,v$, \eqref{eq:ring} and the same argument
give two copies of
\begin{equation}
 -\frac{\partial_u^2+\partial_v^2}{2M}+\frac{t}{9}u^2v^2 .
 \label{eq:twoangle}
\end{equation}
Filling the doublet doubles the potential. These two coordinates
vary only the strengths along fixed Pauli axes.

\section{Exact spectral reconstruction for a qubit}
\label{sec:exact}

Only the leading dependence of the occupied energy on the
rotations enters the matrix Hamiltonian \eqref{eq:effective}.
For a qubit, the same path comparisons can be used to recover
the static spectrum at arbitrary rotation strength. On three
sites the single triangle suffices, as in \eqref{eq:ring}.
Starting with four sites, the comparison of two routes through
different relays supplies the additional information needed to
determine all the levels.

\subsection{The spectrum in terms of two loop sums}

Under the local rule \eqref{eq:pair}, each link has the form
$U_{ji}=S_i^\dagger S_j$, with the same $S_i\in\su(2)$ in
every activation of laboratory $i$. For four distinct labels,
the two paths from $i$ to $\ell$ through $j$ and $m$ give
the difference probability and its sum over four-site cycles
\begin{equation}
 p_{ij\ell m}=\frac18\F{U_{\ell j}U_{ji}-U_{\ell m}U_{mi}},
 \qquad \pfour=\sum_{(ij\ell m)} p_{ij\ell m} .
 \label{eq:four}
\end{equation}
The comparison gives $(1-\frac12\Tr W)/2$, where $W$ is the
transport around $ij\ell mi$, just as in \eqref{eq:click}.
Cyclic permutation and reversal preserve the trace, leaving
three distinct cycles for each set of four labels. As on a
triangle, the probability is independent of the pure input
state for balanced paths with the phase convention of
section~\ref{sec:triangle}.

For $n\geq4$ put $D_4=[(n-3)\pface-\pfour]/4$. The two
measured sums determine the coefficients of the polynomial
\begin{equation}
 F(z)=z^4-nz^3+4\pface z-16D_4 .
 \label{eq:measured}
\end{equation}
Its degree is independent of the number of laboratories and of
the rotation strength. The connection matrix $A=nB=n\id-L$ satisfies
\begin{equation}
 \det(z\id_{2n}-A)=z^{2(n-4)} F(z)^2 .
 \label{eq:det}
\end{equation}
To reconstruct $H$, take the four roots of $F$ with multiplicity
and append $n-4$ zeros. For each entry $z$ in this list take
\begin{equation}
 \varepsilon_\pm(z)=
 \frac{\delta\pm\sqrt{\delta^2+4t^2(n-2+z)}}{2}
 \quad\text{twice each}.
 \label{eq:all}
\end{equation}
Finally include $2[\binom n2-n]$ copies of $\delta$. Indeed,
\eqref{eq:gram} gives the squared singular values $t^2(n-2+z)$,
each twice. The two branches in \eqref{eq:all} account for
one single and one pair amplitude per singular value, including
zero singular values. The remaining pair amplitudes have energy
$\delta$. This counts all $2[n+\binom n2]$ states. The largest
root $z_*$ is positive since the roots sum to $n$. As the lower
branch in \eqref{eq:all} decreases with $z$, the ground energy of
one carrier and the shift for the filled doublet are respectively
\begin{align}
 \varepsilon_{\min}&=
 \frac{\delta-\sqrt{\delta^2+4t^2(n-2+z_*)}}{2},
 \label{eq:qubitenergy}\\
 \Delta E_2&=\D-\sqrt{\D^2-4t^2(n-z_*)}.
 \label{eq:exactshift}
\end{align}
For $n=3$ the list consists of the three roots of
$z^3-3z^2+4\pface$. In this case a single comparison suffices.

The converse also holds at fixed $n,t,\delta$. Remove the
$2[\binom n2-n]$ known copies of $\delta$ from the spectrum of
$H$ and map each remaining level $\varepsilon$ to
\begin{equation}
 z=\frac{\varepsilon(\varepsilon-\delta)}{t^2}-(n-2).
 \label{eq:inverse}
\end{equation}
Both branches give the same $z$. Dividing all resulting
multiplicities by four recovers the list of $n$ entries,
also when a singular value vanishes. For $n\geq4$ remove
$n-4$ zeros and form the monic polynomial of the remaining
roots. Its linear and constant coefficients determine
$\pface$ and $\pfour$ by \eqref{eq:measured}. Thus two such
networks are isospectral if and only if these two sums agree.
Individual contacts and eigenvectors are not determined.

\subsection{Quaternion representation and the quartic polynomial}

Write each contact as a unit quaternion,
\begin{equation}
 S_i=q_{i0}\id+i\boldsymbol q_i\cdot\boldsymbol\sigma,\qquad
 q_i=(q_{i0},\boldsymbol q_i)^\top\in\mathbb R^4,\qquad
 Q_{i\mu}=q_{i\mu},\qquad G=QQ^\top .
 \label{eq:quaternion}
\end{equation}
Here $Q$ is the real $n$ by four array of components. Multiplying
all contacts on the left by the inverse of the relay contact
acts orthogonally on these vectors and preserves every link.
In this basis the relay vector is $(1,0,0,0)^\top$. By
\eqref{eq:click} the probability is the squared length of
the cross product of the vector parts of the two remaining
contacts. Projecting out the relay vector gives precisely the
same expression for the three by three Gram determinant. Hence
\begin{equation}
 p_{ij\ell}=\det G_{J,J},\quad J=\{i,j,\ell\},\qquad
 e_3(G)=\pface,\qquad e_4(G)=\det(Q^\top Q),
 \label{eq:minors}
\end{equation}
where $e_m$ is the elementary symmetric function of degree $m$
of the eigenvalues. The last equality follows from the equality
of the nonzero spectra of $QQ^\top$ and $Q^\top Q$.

The $(j,i)$ block of $A$ is $S_i^\dagger S_j$, including the
diagonal. Stack the blocks $S_j^\dagger$ in a $2n$ by two
matrix $Y$. The Pauli identity
$S_i^\dagger S_j+S_j^\dagger S_i=2G_{ji}\id$ then gives
\begin{equation}
 A=2G\otimes\id_2-YY^\dagger .
 \label{eq:rank}
\end{equation}
Put $K_z=(z\id_n-2G)^{-1}$ away from its poles. Symmetry of
$K_z$ pairs each $S_i S_j^\dagger$ with $S_j S_i^\dagger$,
so $Y^\dagger(K_z\otimes\id_2)Y=\Tr(GK_z)\id_2$.
The determinant lemma gives
\begin{align}
 \det(z\id_{2n}-A)&=f(z)^2,\nonumber\\
 f(z)&=\det(z\id_n-2G)\bigl[1+\Tr(GK_z)\bigr]\nonumber\\
 &=\prod_{i=1}^n(z-2g_i)
 \left(1+\sum_{i=1}^n\frac{g_i}{z-2g_i}\right),
 \label{eq:secular}
\end{align}
where $g_i$ are the eigenvalues of $G$. The expression continues
polynomially through every pole.

This last scalar polynomial occurs in the Seidel spectrum of
complete multipartite graphs \cite{Wang,Souri}. In the formula
of ref.~\cite{Souri}, theorem 1 of the preprint, set $z=\lambda+1$ and replace
the part sizes by the positive $g_i$. The zero $g_i$ contribute
the remaining powers of $z$. In both problems the term of
degree $n-m$ is
\begin{equation}
 (-2)^m(1-m/2)e_m(G)z^{n-m} .
 \label{eq:coefficient}
\end{equation}
Indeed the sum in \eqref{eq:secular} singles out one of the
$m$ factors in each monomial, replacing a factor $-2g_i$ by
$g_i$. This cancels $e_2$ exactly. Here $e_1=n$ and the
four real components of a contact imply $\operatorname{rank}G\leq4$.
Thus only $e_3$ and $e_4$ remain to be measured. The reduction
of the qubit problem to this polynomial uses both the ordering
in \eqref{eq:pair} and the scalar contraction in \eqref{eq:secular}.

\subsection{The fourth moment as a path comparison}
\label{sec:fourwalks}

Newton's identities applied to $f$ give
\begin{equation}
 \frac12\Tr A^4=n^4-16n\pface+64e_4(G).
 \label{eq:newton}
\end{equation}
The fourth moment also follows directly from the path comparisons.
The trace in \eqref{eq:newton} sums over closed walks of four steps,
including steps on the diagonal blocks of $A$. Walks with at most
two distinct labels have identity transport. For three distinct
labels, a repeat at opposite positions gives two backtracks,
whereas a repeat at adjacent positions leaves a triangle.
Adjacency includes the last and first positions of the walk.
Each triangle occurs with four possible positions for the repeated
step and six ordered traversals. Each simple four-cycle has eight
traversals. The deficit of the normalised trace on each loop equals
twice its difference probability, giving
\begin{equation}
 n^4-\frac12\Tr A^4=48\pface+16\pfour .
 \label{eq:walks}
\end{equation}
Comparing \eqref{eq:newton} and \eqref{eq:walks} proves
$e_4(G)=D_4$ and completes the proof of \eqref{eq:det}.
For three labels $e_4=0$ and the expansion stops at $e_3$.

In particular $\pfour\leq(n-3)\pface$. Applied to any four
laboratories in isolation this inequality compares their three
four-step cycles with their four triangles. Equality holds on
that subset exactly when its four contact vectors are linearly
dependent. If the full array has rank at most three, the
triangle sum already gives the spectrum for arbitrary rotation
strengths within that family.

\subsection{Identical triangles and different ground energies}
\label{sec:sharp}

Take $n=4$ and form four unit quaternions from the rows of
\[
 Q=\begin{pmatrix}
 1&1&1&1\\
 1&1&-1&-1\\
 1&-1&1&-1\\
 1&-1&-1&1
 \end{pmatrix}
 \operatorname{diag}(\sqrt{r_0},\sqrt{r_1},\sqrt{r_2},\sqrt{r_3}),
 \qquad r_i\geq0,\quad\sum_i r_i=1 .
\]
Every order-three minor of the sign matrix has absolute value four.
By the Cauchy\textendash Binet formula, each face has the same probability $16\sum_{i<j<\ell}r_i r_j r_\ell$, and $D_4=256 r_0r_1r_2r_3$. Compare the two choices
\[
 r^{(a)}=(1-2w,w,w,0),\qquad
 r^{(b)}=(1-3u,u,u,u),\qquad
 w^2(1-2w)=u^2(3-8u) .
\]
For small positive $u$ take the small positive solution $w=\sqrt3\,u+O(u^2)$. All four probabilities agree between the two networks, while $D_4^{(a)}=0$ and $D_4^{(b)}=256(1-3u)u^3$. Both families approach identity contacts. They are smooth in $s=\sqrt u$ on using signed square roots for the small vector components.

At $\pface=D_4=0$ the largest root is $4$. Implicit differentiation of the quartic gives $\partial z_*/\partial D_4=1/4$ there. Holding $\pface$ equal between the devices gives
\begin{equation}
 \Delta E_2^{(b)}-\Delta E_2^{(a)}
 =-\frac{128t^2}{\sqrt{\delta^2+24t^2}}u^3+O(u^4),
 \qquad \pface=64u^2(3-8u).
 \label{eq:split}
\end{equation}
The splitting is of order $\pface^{3/2}$. Any estimator based on the complete list of face probabilities has an error of at least half this absolute splitting on one member of the pair. Thus the exponent in \eqref{eq:prediction} is sharp even for local
qubit rotations.

For example, take $u=0.01$, $t=1$ and $\delta=0$. Each of the
four triangles has probability $0.004672$ in either network.
The four-cycle sums are $0.018688$ and $0.01769472$, respectively.
Equation~\eqref{eq:exactshift} gives filled energy shifts
$0.00191218$ and $0.00188668$ in the same units. These two
values can be distinguished by spectroscopy even when every
triangle probability is known exactly.

\subsection{The sixth-order correction for a qubit}
\label{sec:sixth}

The leading discrepancy between the energy predicted from
$\pface$ and the exact energy \eqref{eq:exactshift} can be
expressed in the matrix coordinates of section~\ref{sec:potential}. The potential in \eqref{eq:quartic}
depends on pairs of generators. The four-site measurements also
probe triples of generators. For a qubit, the centred traceless generators
have the form $H_i=\boldsymbol h_i\cdot\boldsymbol\sigma$ and
$X^a=\boldsymbol x_a\cdot\boldsymbol\sigma$. Their second moments
form the real symmetric matrix
\begin{equation}
 C=\sum_i\boldsymbol h_i\boldsymbol h_i^\top
   =\sum_a\boldsymbol x_a\boldsymbol x_a^\top .
 \label{eq:second}
\end{equation}
Since $[X^a,X^b]=2i(\boldsymbol x_a\times\boldsymbol x_b)
\cdot\boldsymbol\sigma$, the sum of squared areas and the
sum of squared volumes of these vectors obey
\begin{align}
 \V(X)&=8e_2(C)=4\bigl[(\Tr C)^2-\Tr(C^2)\bigr],\nonumber\\
 \det C&=\sum_{a<b<c}
 \left(\frac{\Tr([X^a,X^b]X^c)}{4i}\right)^2 .
 \label{eq:volumes}
\end{align}
The second identity follows by expanding the Gram determinant
in squared three by three minors. The first quantity is measured
at leading order by triangles. The second determines the first
correction to the energy predicted from their measured sum.

Indeed, divide the last three columns of the quaternion array
in \eqref{eq:quaternion} by $s$. The resulting rows approach
$(1,\boldsymbol h_i^\top)$ with error $O(|s|)$. Since
$\sum_i\boldsymbol h_i=0$, the limiting column Gram matrix is
$\operatorname{diag}(n,C)$. Restoring the column factors gives
\begin{equation}
 D_4=ns^6\det C+O(|s|^7) .
 \label{eq:fourth}
\end{equation}
At zero rotation the root $z_*=n$ is simple, with
$F'(n)=n^3$. Expanding \eqref{eq:measured} and
\eqref{eq:exactshift} about this root gives
\begin{align}
 \Delta E_2
 &=\frac{8t^2}{n^2\D}\pface-\frac{32t^2}{n^3\D}D_4
     +O\bigl((\pface+D_4)^2\bigr),\label{eq:shiftseries}\\
 \Delta E_2-\frac{8t^2}{n^2\D}\pface
 &=-\frac{32t^2s^6}{n^2\D}\det C+O(|s|^7).
 \label{eq:sixth}
\end{align}
The subtraction in \eqref{eq:sixth} uses the \emph{measured}
$\pface$. Replacing it by the quartic in \eqref{eq:facequartic}
would discard higher terms in the triangle probabilities
themselves, including contributions at sixth order. The correction
in \eqref{eq:sixth} concerns fixed settings. For moving settings
the derivatives of the occupied state can contribute at the same
order, as discussed in section~\ref{sec:slow}.

For the contact \eqref{eq:localT}, set $a_i=s\alpha_i$ and
$b_i=s\beta_i$. All tangent vectors lie in a common plane and hence
$\det C=0$. Choose the last axis perpendicular to that plane.
The scalar column of $Q$ stays bounded, the next two columns
are $O(s)$ and the last is $O(s^2)$. Each four by four minor is
therefore $O(s^4)$. Summing their squares gives $D_4=O(s^8)$,
so \eqref{eq:shiftseries} reduces to
\begin{equation}
 \Delta E_2=\frac{8t^2}{n^2\D}\pface+O(s^8)
 \qquad\text{for the two-angle contact}.
 \label{eq:plane}
\end{equation}
Along any fixed direction with $\V(X)>0$ this error is
$O(\pface^2)$. The improvement concerns the tangent plane.
Products of the two rotations can leave that plane at second
order, so the condition $\operatorname{rank}G\leq3$ of
section~\ref{sec:fourwalks} need not hold.

\section{Discussion}

The condition for attaining the unrotated ground energy in
\eqref{eq:ringform} compares the same two routes as the
interferometer. On the complete network, \eqref{eq:prediction}
converts this comparison into a filled-band energy, fixing the
coupling in \eqref{eq:effective} before any inertia is assigned
to the settings. Releasing the sender first removes the
interaction, and deleting edges can make a noncommuting pair
invisible to spectroscopy.

For a qubit, spectroscopy at a common setting fixes $t,\delta$.
At a second setting, comparisons on $\binom n3+3\binom n4$ cycles
determine the spectrum by \eqref{eq:measured} and \eqref{eq:all}.
Near the common setting $D_4$ is a sixth-order difference between
two fourth-order quantities. The leading prediction
\eqref{eq:prediction} avoids this subtraction.

Changing $\delta$ at fixed rotations leaves the loop probabilities
unchanged. The coupling, however, approaches $t^2/(n\delta)$ at
large positive detuning. Testing this dependence requires coherent
transfer in addition to the exchange process of appendix~\ref{app:contact}.

\acknowledgments
\href{https://openai.com/codex/}{OpenAI Codex} (GPT-6) assisted
with the development and verification of calculations based on
the author's research notes, including the spectral reconstruction
and the expansion for small rotations. The same system assisted with
literature searches and the preparation and revision of the
manuscript and its source code. It also generated and ran
numerical checks against direct diagonalisation.

\appendix
\section{The exchange contact and the area of a face}
\label{app:contact}

Consider six laboratories joined by the twelve edges of an octahedron.
The graph specifies which pairs can communicate directly. No lengths
have been assigned to its edges. Each edge $e$ carries two qubits
$a,b$ with occupation projectors $n_a,n_b$. Write
\begin{equation}
 K_e=n_a+n_b,\qquad H_{\rm link}=\Delta\sum_e K_e,\qquad
 q=\frac{1}{1+\exp(\beta\Delta)}=\frac14 .
 \label{eq:gibbs}
\end{equation}
The reference preparation is the product Gibbs state at
$\beta\Delta=\log 3$. The calculation of the success probability
applies to arbitrary initial states of the edge.

The carrier has a logical qubit and a flag $c$. The receiver obtains
the message if $c=0$, while $c=1$ signals an erasure. During an
attempt the flag exchanges excitations with the two qubits of the
edge according to
\begin{equation}
 H_{\rm c}=H_{\rm diag}+
 \sum_{j=a,b}J_j\bigl(\sigma_c^+\sigma_j^-+\sigma_j^+\sigma_c^-\bigr),
 \qquad [H_{\rm c},K_e+n_c]=0 ,
 \label{eq:contact}
\end{equation}
where $H_{\rm diag}$ is diagonal in the occupation basis and both
real couplings are nonzero. Independent phase flips of the three
qubits give the generator
\begin{equation}
 \mathcal L\rho=-i[H_{\rm c},\rho]
 +\sum_{j=a,b,c}\gamma_j(Z_j\rho Z_j-\rho),\qquad
 Z_j=\id-2n_j,\quad \gamma_j>0 .
 \label{eq:dephasing}
\end{equation}
The identity acts on the message throughout the contact.

To calculate the success probability at long times, consider an
eigenoperator $Y$ of $\mathcal L$ with purely imaginary eigenvalue.
Since
\begin{equation}
 \operatorname{Re}\Tr(Y^\dagger\mathcal L Y)
 =-\frac12\sum_j\gamma_j\F{[Z_j,Y]},
\end{equation}
$Y$ must be diagonal. The commutator of $H_{\rm c}$ with a diagonal
matrix has zero diagonal, so the eigenvalue vanishes. Equating
the off-diagonal entries of the commutator to zero makes the entries
of $Y$ equal on configurations connected by an exchange. A single
excitation can visit all three sites, and the same holds for a
single vacancy. Thus the stationary state is uniform within each
sector of fixed occupation $m$, with the initial sector weights.
Boundedness of the finite-dimensional evolution excludes a growing
Jordan block at zero.

The flag is occupied in a fraction $m/3$ of the configurations in
that sector. If its initial occupation is $r$, it follows that
\begin{equation}
 p_e=1-\frac{r+\langle K_e\rangle}{3}.
 \label{eq:transmission}
\end{equation}
The flag is initially independent of the link and has state
$\id/2$. The same state results from equilibration under a
nonzero transverse field with dephasing before contact, since
the only diagonal matrix commuting with the field is scalar.
For edge occupations $00,10,01,11$ the respective success
probabilities are $5/6,1/2,1/2,1/6$.

At the reference point $p_e=p_0=2/3$. With one fresh edge preparation
per attempt the expected cost of sharing a Bell pair directly is
$\ell_e=1/p_e=3/2$ in units of one attempt. Any route using two
or more edges requires at least two attempts, so this direct cost
remains the shortest one under small variations. This comparison
counts only transmissions and allows local operations at no cost.

An example of the information contained in these scalar measurements
is the first variation of the entropy of a triangular face $f$.
Measure the entropy on a separate copy of the three edges before
contact. The reference state $\omega_f$ satisfies
$-\log\omega_f=(\log 3)\sum_{e\in f}K_e+\mathrm{const.}$, so
differentiating its von Neumann entropy gives
\begin{equation}
 \delta S_f=(\log 3)\sum_{e\in f}\delta\langle K_e\rangle .
\end{equation}
The three lengths $\ell_e$ also determine a Euclidean triangle
near this reference. At equal sides $\ell$ the derivative of its
area with respect to any one side is $\ell/(2\sqrt3)$. Using
\eqref{eq:transmission} at fixed $r$ gives
\begin{equation}
 \delta A_f=\frac{1}{6\sqrt3\,p_0^3}
 \sum_{e\in f}\delta\langle K_e\rangle,\qquad
 \delta S_f=6\sqrt3\,p_0^3\log 3\,\delta A_f .
 \label{eq:area}
\end{equation}
This is a statement about a single face. Adjacent faces share a
link, so adding their entropies would count that link twice.

\end{document}